\documentclass[a4paper,11pt]{article}
\usepackage{jheppub} 
\usepackage{lineno}
\usepackage{xspace}
\usepackage{placeins}

\newcommand{\cparameter}{C-parameter\xspace}
\newcommand{\dparameter}{D-parameter\xspace}

\newcommand{\alephexp}{\textsc{Aleph}\xspace}
\newcommand{\delphi}{\textsc{Delphi}\xspace}
\newcommand{\lthree}{L3\xspace}
\newcommand{\opal}{\textsc{Opal}\xspace}
\newcommand{\sld}{\textsc{SLD}\xspace}
\newcommand{\openloops}{\textsc{OpenLoops}\xspace}
\newcommand{\caesar}{\textsc{Caesar}\xspace}
\newcommand{\ares}{\textsc{Ares}\xspace}
\newcommand{\sherpa}{\textsc{Sherpa}\xspace}
\newcommand{\comix}{\textsc{Comix}\xspace}
\newcommand{\amegic}{\textsc{Amegic}\xspace}
\newcommand{\pythia}{\textsc{Pythia}\xspace}

\preprint{CERN-TH-2026-359}

\title{NNLL resummation of Sudakov Shoulder logarithms in the distribution of the C-parameter}

\author[a]{Andrea Banfi}
\affiliation[a]{Department of Physics and Astronomy, University of Sussex,\\
Brighton BN1 9QH, United Kingdom}

\author[b]{Daniel Reichelt}
\affiliation[b]{Theoretical Physics Department, CERN,\\
CH-1211 Geneva, Switzerland}

\emailAdd{d.reichelt@cern.ch}

\abstract{We present a calculation for the \cparameter around its leading order endpoint. In this region, shoulder logarithms enhance the cross section. We show how to resum them to next-to-next-to-leading logarithmic (NNLL) accuracy based on existing results for the \dparameter and match to fixed-order calculations up to third power in the strong coupling. Further, we obtain hadronisation corrections from transfer matrices with \sherpa and compare our calculation to data measured in electron-positron collisions at the Z-pole. The resummation improves the behaviour of the distribution directly above the shoulder relative to fixed order calculations, and NNLL improves the description of data relative to NLL. Despite these improvements, we do not find a satisfactory description of the data. This calls for a more sophisticated treatment of the \cparameter spectrum below the shoulder, higher-order calculations far above the shoulder and an improved treatment of hadronisation corrections.}

\begin{document}
\maketitle
\flushbottom

\section{Introduction}
\label{sec:intro}
A traditional class of observables used to test precision calculations in Quantum Chromodynamics (QCD) is the so-called event shape variables measured on hadronic final states in $e^+e^-$ collisions.
Examples include the thrust~\cite{Brandt:1964sa,Farhi:1977sg}, hemisphere masses \cite{Clavelli:1981yh}, broadening variables \cite{Rakow:1981qn,Catani:1992jc} and the \cparameter~\cite{Parisi:1978eg,Donoghue:1979vi,Ellis:1980wv}, the observable this work is concerned with.
They serve a number of practical purposes, from precision calculations aimed at determining the strong coupling \cite{Becher:2008cf,Abbate:2010xh,Gehrmann:2012sc,Hoang:2015hka,Abbate:2012jh,dEnterria:2022hzv} to the tuning of Monte Carlo event generators \cite{Buckley:2009bj,Skands:2014pea,Knobbe:2023njd,AlKadhim:2025npf,Divisova:2025xqp,Iskauskas:2026rxi,Masouminia:2026nvg}, and even to a potential use to tag final states at future Higgs factories \cite{Gao:2016jcm,Knobbe:2023njd}.
Precision calculations for such observables typically combine order-by-order predictions in the strong coupling, augmented with resummation of large logarithms that appear in the two-jet limit.
Calculations in this regime have been performed early on at NLL \cite{Catani:1991bd,Catani:1991kz,Catani:1992ua,Catani:1992jc,Catani:1998sf}, have been used as prototype for automated NNLL resummations~\cite{Banfi:2014sua, Banfi:2018mcq}, have reached impressive precision now with up to N$^3$LL \cite{Becher:2008cf,Abbate:2010xh,Chien:2010kc,Hoang:2014wka,Abbate:2012jh}, and most recently N$^4$LL~\cite{Abreu:2026kjj} for the \cparameter specifically.

It has been realised early on~\cite{Catani:1997xc} that the two-jet limit is not the only region where fixed-order calculations diverge and large logarithms need to be resummed.
This is most obvious in the case of the \cparameter, which exhibits a visible shoulder in its leading order spectrum.
Nevertheless, other observables also exhibit these so-called shoulder logarithms, wherever the fixed-order spectrum is non-analytic.
Resummation of this class of logarithms has received renewed attention in recent years with several notable calculations~\cite{Bhattacharya:2022dtm,Bhattacharya:2023qet,Benitez:2025vsp,Clingerman:2026ynw}.
Famously, the NLL resummation for the shoulder logarithms of \cparameter was the subject of one of the first papers on collider phenomenology written by an AI agent under human supervision~\cite{Schwartz:2026ekw}.
We present here an NNLL accurate calculation for the same observable, based on the available resummation of \cparameter and \dparameter~\cite{Banfi:2001pb,Arpino:2019ozn} in the \ares formalism~\cite{Banfi:2014sua}.
While we finished the work on this manuscript, Ref.~\cite{Aglietti:2026ksi} appeared, which combines N$^3$LL resummation around the two-jet limit with shoulder resummation at the same NNLL accuracy that we present here.
The calculation is performed in a different formalism, and we hope a detailed comparison can lead to additional insights in the future.

In Sec.~\ref{sec:formalism} we describe the setup of our calculation and the relation of \dparameter resummation to shoulder resummation, while the actual formulas for \cparameter and \dparameter at NNLL are collected in App.~\ref{app:formalism} for completeness. We comment on some practicalities of the implementation in Sec.~\ref{sec:impl}, then validate the resummation against fixed order in Sec.~\ref{sec:val} and present a first data comparison in Sec.~\ref{sec:data}. We conclude in Sec.~\ref{sec:conclusion}.

\section{Resummation formalism}
\label{sec:formalism}
The \cparameter and the \dparameter are defined in terms of the linearised momentum tensor, or Parisi tensor~\cite{Parisi:1978eg,Donoghue:1979vi},
\begin{equation}
    \Theta^{\alpha\beta} = \frac{1}{\sum_i |\vec{p}_i|}\sum_i \frac{p_i^\alpha p_i^\beta}{|\vec{p}_i|}~,
\end{equation}
where the sums run over all final state particles with three-momenta $\vec{p}_i$, and $\alpha,\beta\in\{1,2,3\}$.
Its eigenvalues $\lambda_1\geq\lambda_2\geq\lambda_3\geq0$ satisfy $\lambda_1+\lambda_2+\lambda_3=1$, and
\begin{equation}
    C = 3\left(\lambda_1\lambda_2+\lambda_2\lambda_3+\lambda_3\lambda_1\right)~,\qquad D = 27\,\lambda_1\lambda_2\lambda_3~.
\end{equation}
Using the normalisation of the eigenvalues, the \cparameter can be written as
\begin{equation}
    C = \frac{3}{4} + \tilde{d} + \tilde{c}~,
\end{equation}
with
\begin{equation}
    \tilde{c} = -\frac{3}{4}\left(\lambda_1-\lambda_2\right)^2\,,\;\tilde{d} = \frac{3}{2} \lambda_3\left(1-\frac{3}{2}\lambda_3\right)~.
\end{equation}
Since $\tilde{c}\leq 0\leq\tilde{d}$, values $C>3/4$ require $\lambda_3>0$, i.e. a non-planar event with at least four partons.
For a planar event, in particular any three-parton event, we have $C=3/4+\tilde{c}$.
Close to the shoulder, where $\lambda_3$ is small and $\lambda_1\approx\lambda_2\approx 1/2$, we have $D\approx\frac{27}{4}\lambda_3$ and hence $\tilde{d} \approx \frac{2}{9} D$.

We now show that a change in the spectrum of $c=C-3/4$ above the shoulder is proportional to the cumulative distribution of $\tilde{d}$.
At order $\alpha_s$ the position of the shoulder corresponds to three-parton symmetric ``Mercedes'' events, where all three partons have the same energy. 
Close to the shoulder, we can then replace $\tilde{d}\to \frac{2}{9} D$, and use the known resummation at NNLL accuracy~\cite{Arpino:2019ozn} corresponding to symmetric Mercedes events. 

We start by making some exact manipulations of the cumulative distribution of $c$. To consider only events with more than three partons, we consider rather its complement, i.e. the integral of the spectrum from some value up to the endpoint. This is defined as
\begin{equation}
    \bar{\Sigma}(c) = \sum_n \int {\rm d}\Phi_n |M_n|^2\Theta(\tilde{d}+\tilde{c}-c)~.
\end{equation}
The differential distribution in the \cparameter is given by 
\begin{equation}
\frac{d\sigma}{dc} = -\frac{d}{dc}\bar{\Sigma}(c)\,.
\end{equation}
By adding a zero of the form $\min(\tilde{d}-c,0)+\max(c-\tilde{d},0) = 0$, we can isolate a term containing logarithmic contributions and one free of them,\footnote{Note we could equally well work with the spectrum ${\rm d}\sigma/{\rm d}c$ directly, which here would correspond to adding and subtracting $\Theta(c-\tilde{d})\delta\left(\tilde{c}\right)$, and later we would obtain $\delta$ distributions instead of $\Theta$ functions and so on.}
\begin{align}
    \bar{\Sigma} &= \bar{\Sigma}_{\rm no-veto} + \bar{\Sigma}_{\rm veto}~,\\
    \label{eq:no-veto}
    \bar{\Sigma}_{\rm no-veto} &= \sum_n \int {\rm d}\Phi_n |M_n|^2\left[\Theta(\tilde{d}+\tilde{c}-c) + \min\left(\tilde{d}-c,0\right)\delta\left(\tilde{c}\right)\right]~,\\
    \bar{\Sigma}_{\rm veto} &= \sum_n \int {\rm d}\Phi_n |M_n|^2 \delta\left(\tilde{c}\right)\max\left(c-\tilde{d},0\right)~.
\end{align}
Integrating the first term of $\bar{\Sigma}_{\rm no-veto}$ over the region $\tilde{c}\to 0$ gives a contribution proportional to $\max(\tilde{d}-c,0)$.
The second term removes its non-analytic dependence on $c$ and leaves a contribution linear in $\tilde{d}-c$.
Hence $\bar{\Sigma}_{\rm no-veto}$ does not contain any logarithms in $c$, and we can expand it for small values of $c$, obtaining
\begin{align}
    \bar{\Sigma}_{\rm no-veto}(c) &\approx \sum_n \int {\rm d}\Phi_n |M_n|^2\left[\Theta(\tilde{d}+\tilde{c}) - c\,\delta\left(\tilde{c}+\tilde{d}\right)\right]\\
    &= \bar{\Sigma}(0) - c \left.\frac{{\rm d}\sigma}{{\rm d}c}\right|_{c=0}~.
\end{align}
Hence $\bar{\Sigma}_{\rm no-veto}$ only contributes a constant to the differential distribution above the shoulder.
The second term, $\bar{\Sigma}_{\rm veto}$, named after the fact that it imposes a veto on out-of-plane emissions contributing to $\tilde d$, can be factorised as~\cite{Banfi:2018mcq}
\begin{equation}
    \bar{\Sigma}_{\rm veto} = \int {\rm d}\Phi_B\, \frac{{\rm d}\sigma_B}{{\rm d}\Phi_B}\, \mathcal{H}\,\sum_n \frac{1}{n!} \int \prod_{i=1}^n [{\rm d}k_i]\, M^2(\{k_i\}) \delta\left(\tilde{c}\left(\Phi_B,\{k_i\}\right)\right)\max\left(c-\tilde{d},0\right)~,
\end{equation}
where $\Phi_B$ is the phase space of the three-parton Born configuration, $M^2(\{k_i\})$ is the squared amplitude for $n$ soft and/or collinear emissions $k_i$ off it, and $\mathcal{H}$ contains the virtual corrections.
Note that we do not need to know the exact form of $\mathcal{H}$ or $M^2(\{k_i\})$, but we only need the fact that the soft and/or collinear matrix elements factorise from the Born cross section.
The function $\tilde{c}$ significantly depends on the emissions $k_i$ only through the recoil inside the event plane, which corresponds to a power correction.
Neglecting that, $\delta(\tilde{c})$ only acts on the Born phase space and fixes it to the symmetric three-jet configuration, where the three partons have equal energy fractions $x_i=2E_i/Q=2/3$.
All remaining factors are evaluated at this configuration, and we can perform the Born integral
\begin{equation}
    \int {\rm d}\Phi_B\, \frac{{\rm d}\sigma_B}{{\rm d}\Phi_B}\, \delta\left(\tilde{c}\left(\Phi_B\right)\right) = A~,
\end{equation}
where $A$ is the leading order distribution at the shoulder, given with a slightly different prefactor as $A(3/4^-)$ in \cite{Catani:1997xc},
\begin{equation}
  A = \frac{\alpha_s}{2\pi} \frac{256}{243}\pi\sqrt{3}C_F~.
\end{equation}
At this point we could in principle take the derivative and arrive at
\begin{equation}
    \frac{{\rm d}\bar{\Sigma}_{\rm veto}}{{\rm d}c} = A\left[ \mathcal{H}\,\sum_n \frac{1}{n!}  \int \prod_{i=1}^n [{\rm d}k_i]\, M^2(\{k_i\}) \Theta\left(c-\tilde{d}\right)\right] = A \Sigma_{\tilde{d}}(c)~,
\end{equation}
where $\Sigma_{\tilde{d}}$ is the cumulant of $\tilde{d}$ for the symmetric Born configuration. Up to power corrections, it coincides with that of the rescaled \dparameter for the same configuration, $\Sigma_{\tilde{d}}(c)\approx\Sigma_D\left(\frac{9}{2}c\right)$. In practice we average over Born configurations in a small region around the symmetric point, see Sec.~\ref{sec:impl}. We hence find
\begin{equation}
    \frac{{\rm d}\sigma}{{\rm d}c} \approx \left.\frac{{\rm d}\sigma}{{\rm d}c}\right|_{c=0} - A \Sigma_D\left(\frac{9}{2}c\right)~.
\end{equation}
The step of height $A$ in the leading order distribution is thus smeared out.
The distribution is continuous at $c=0$, where $\Sigma_D$ vanishes, and the full drop by $A$ is only recovered where the emissions out of the event plane are no longer constrained, $\Sigma_D\to 1$.
This result holds for the differential distribution. However, in order to guarantee that the \cparameter distribution integrates to the total cross section, we derive the corresponding formula for the cumulant. We start from
\begin{align}
    \bar{\Sigma}_{\rm veto} &= A \left[ \mathcal{H}\,\sum_n \frac{1}{n!} \int \prod_{i=1}^n [ {\rm d}k_i]\, M^2(\{k_i\}) \max\left(c-\tilde{d},0\right)\right] \\
    &= A c\left[\int_0^1 {\rm d}x\; \mathcal{H}\,\sum_n \frac{1}{n!}  \int \prod_{i=1}^n [{\rm d}k_i]\, M^2(\{k_i\}) \Theta\left(xc-\tilde{d}\right)\right] \\
    &= Ac\int_0^1 {\rm d}x\, \Sigma_{\tilde{d}}(xc)~.
\end{align}
In the second line we used $\max(c-\tilde{d},0) = c\int_0^1{\rm d}x\,\Theta(xc-\tilde{d})$.
This result holds up to power corrections, i.e.~at any logarithmic order.
At NNLL, the resummed cumulant takes the form
\begin{align}
    \Sigma_{\tilde{d}} (xc) &\approx \Sigma_D\left(\frac{9}{2}xc\right)\nonumber\\
    &= e^{-R(L+\ln(1/x))} \Bigg[\mathcal{F}_{\rm NLL}(R^\prime(L+\ln 1/x))\left(1+\frac{\alpha_s}{2\pi}\left(H^{(1)}+C^{(1)}_{\rm hc}(\lambda)\right)\right)\nonumber\\
    &\hphantom{{}= e^{-R(L+\ln(1/x))} \Bigg[}+\frac{\alpha_s}{\pi}\delta\mathcal{F}(L+\ln 1/x)\Bigg]~,
\end{align}
with $L=\ln\frac{2}{9c}$, i.e.~the logarithm of the inverse \dparameter at $D=\frac{9}{2}c$.
The radiator $R$ and its derivatives $R^\prime$ and $R^{\prime\prime}$, the function $\mathcal{F}_{\rm NLL}$, and the constants $H^{(1)}$ and $C^{(1)}_{\rm hc}$ are collected in App.~\ref{app:formalism}, where also the individual contributions to $\delta\mathcal{F}$ are listed.
We expand, dropping terms beyond NNLL accuracy,
\begin{align}
    R(L+l) &\approx R(L) + (R^\prime+\delta R^\prime_{\rm NNLL})l + \frac{1}{2}R^{\prime\prime}l^2~,\\
    e^{-R(L+l)} &\approx e^{-R(L)}e^{-R^\prime l}\left(1-\delta R^\prime_{\rm NNLL} l - \frac{1}{2}R^{\prime\prime}l^2\right)~,\\
    \mathcal{F}_{\rm NLL}(R^\prime(L+l)) &\approx \mathcal{F}_{\rm NLL}(R^\prime) + \mathcal{F}_{\rm NLL}^\prime R^{\prime\prime} l~,\\
    \delta\mathcal{F}(L+l) &\approx \delta\mathcal{F}(L)~,
\end{align}
We find
\begin{align}
    \bar{\Sigma}_{\rm veto}(c) &\approx A c e^{-R} \int_0^1 {\rm d}x  e^{-R^\prime \ln 1/x} \Bigg[\mathcal{F}_{\rm NLL}\left(1+\frac{\alpha_s}{2\pi}\left(H^{(1)}+C^{(1)}_{\rm hc}(\lambda)\right)\right)\nonumber\\
    &\qquad +\frac{\alpha_s}{\pi}\delta\mathcal{F} + \mathcal{F}_{\rm NLL}^\prime R^{\prime\prime} \ln 1/x - \mathcal{F}_{\rm NLL}\,\delta R^\prime_{\rm NNLL}\ln 1/x - \frac{1}{2}\mathcal{F}_{\rm NLL}R^{\prime\prime}\ln^2 1/x\Bigg]~.
\end{align}
Using
\begin{equation}
    \int_0^1 {\rm d}x\, e^{-R^\prime \ln 1/x} \ln^k 1/x = \frac{k!}{\left(1+R^\prime\right)^{1+k}}~,
\end{equation}
we arrive at
\begin{align}
    \bar{\Sigma}_{\rm veto}(c) &\approx A c e^{-R} \Bigg[\frac{\mathcal{F}_{\rm NLL}\left(1+\frac{\alpha_s}{2\pi}\left(H^{(1)}+C^{(1)}_{\rm hc}(\lambda)\right)\right) +\frac{\alpha_s}{\pi}\delta\mathcal{F}}{1+R^\prime}\nonumber\\
      &\hphantom{{}\approx A c e^{-R} \Bigg[} + \frac{\mathcal{F}_{\rm NLL}^\prime R^{\prime\prime} - \mathcal{F}_{\rm NLL}\,\delta R^\prime_{\rm NNLL}}{\left(1+R^\prime\right)^2} - \frac{\mathcal{F}_{\rm NLL}R^{\prime\prime}}{\left(1+R^\prime\right)^3}\Bigg]\\
      &\equiv A c \tilde{\Sigma}_{\rm veto}(c)~.
\end{align}
Compared to the \dparameter cumulant, the integral over $x$ generates additional inverse powers of $1+R^\prime$.
The first term has the structure of the \dparameter result divided by $1+R^\prime$, while the remaining terms are pure NNLL corrections.

\section{Practical Implementation}
\label{sec:impl}
The previous section derived all formulae necessary to implement the shoulder resummation, based on the existing resummations of the \cparameter and \dparameter to NNLL accuracy.
However, several considerations are important in practice to arrive at a meaningful distribution over a wide range of the spectrum.
Firstly, we need to ensure that the shoulder logarithms vanish at the kinematical endpoint by setting
\begin{equation}
  L \to \ln(1+x_L(2/9c-8/9))~.
\end{equation}
Our central choice for $x_L$ is $x_L=27/16$, such that for small $c$ the logarithm becomes $L=\ln\frac{3}{8c}=\ln\frac{1}{\delta}$, with $\delta=\frac{8}{3}c$ as in Eq.~(3.13) of~\cite{Catani:1997xc}.
We also rescale the shoulder cumulant such that at the endpoint, $L=0$, it reduces to its first order expansion,
\begin{equation}
  \tilde{\Sigma}_{\rm veto}(c) \to \frac{1+\tilde{\Sigma}^{(1)}_{\rm veto}(L=0)}{\tilde{\Sigma}_{\rm veto}(L=0)}\tilde{\Sigma}_{\rm veto}(c)~,
\end{equation}
where $\tilde{\Sigma}^{(1)}_{\rm veto}$ is the $\mathcal{O}(\alpha_s)$ coefficient in the expansion of $\tilde{\Sigma}_{\rm veto}$.
The final cumulant is
\begin{equation}
\label{eq:Sigma-matched}
  \Sigma(C) = \Sigma_C^{\rm match} (C) - \Theta(C-3/4) Ac \Big\langle \tilde{\Sigma}_{\rm veto}(C-3/4) - \tilde{\Sigma}_{\rm veto}^{\rm exp}(C-3/4)\Big\rangle_{C(\Phi_B)=(3/4)_-}~,
\end{equation}
where $\tilde{\Sigma}_{\rm veto}^{\rm exp}$ is the expansion of $\tilde{\Sigma}_{\rm veto}$ to the order of the fixed order calculation, and the brackets denote the average over Born configurations at the shoulder, weighted with the Born cross section.\footnote{Since this calculation is performed numerically with \sherpa, in practice we select a small slice of phase space below $C=3/4$.}
Furthermore,
\begin{equation}
  \Sigma_C^{\rm match}(C) = \Sigma_C^{\rm res}(C) - \Sigma_C^{\rm exp}(C) + \Sigma_C^{\rm fo} (C)
\end{equation}
is the sum of the fixed order and resummed \cparameter cumulant, with the expansion of the resummed result subtracted out.
Here the resummation refers to the ordinary resummation of \cparameter around $C\to0$, and the above is the conventional expression that would appear for it in an additive matching. In practice, it replaces $\Sigma_{\rm no-veto}$, defined in eq.~\eqref{eq:no-veto} above the shoulder.
For the \cparameter we similarly modify the logarithm,
\begin{equation}
  L \to \ln(1+x_L(1/C-1))~,
\end{equation}
with the central choice $x_L=6$ in this case.
This leaves its endpoint at $1$ but makes sure we resum logarithms of the form $\ln 6/C \sim \ln 1/\tau$.
The resummation of the \cparameter and \dparameter needed to implement eq.~\eqref{eq:Sigma-matched} can be taken from the literature~\cite{Banfi:2014sua,Banfi:2018mcq,Arpino:2019ozn}. After some simplifications, in particular taking into account that all emitting dipoles contribute on equal footing to the \dparameter cumulant, we arrive at our final expressions, summarised in App.~\ref{app:formalism}.

\FloatBarrier

\section{Validation and matching to fixed order}
\label{sec:val}
\begin{figure}[!htb]
    \centering
    \includegraphics[width=0.49\linewidth]{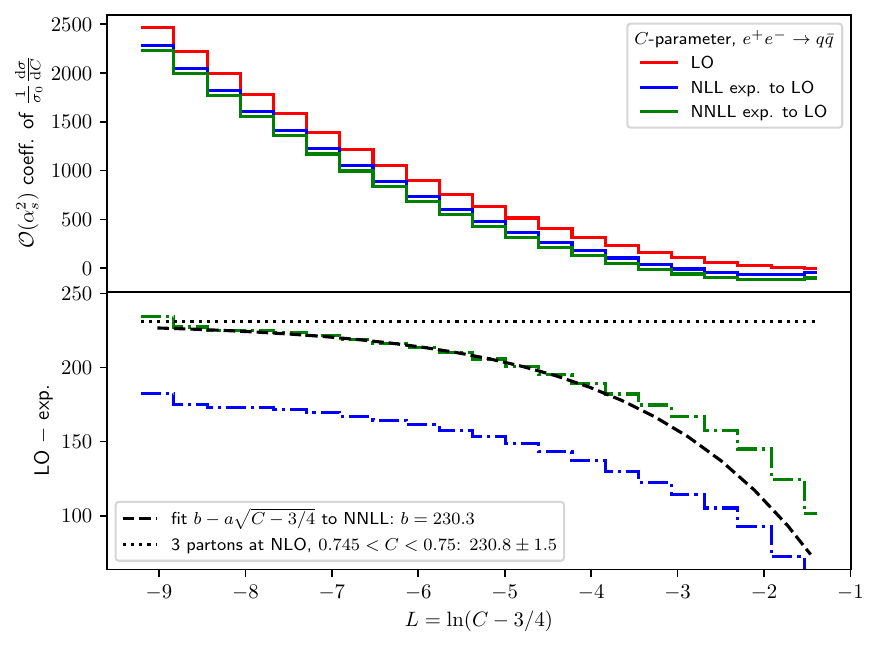}
    \includegraphics[width=0.49\linewidth]{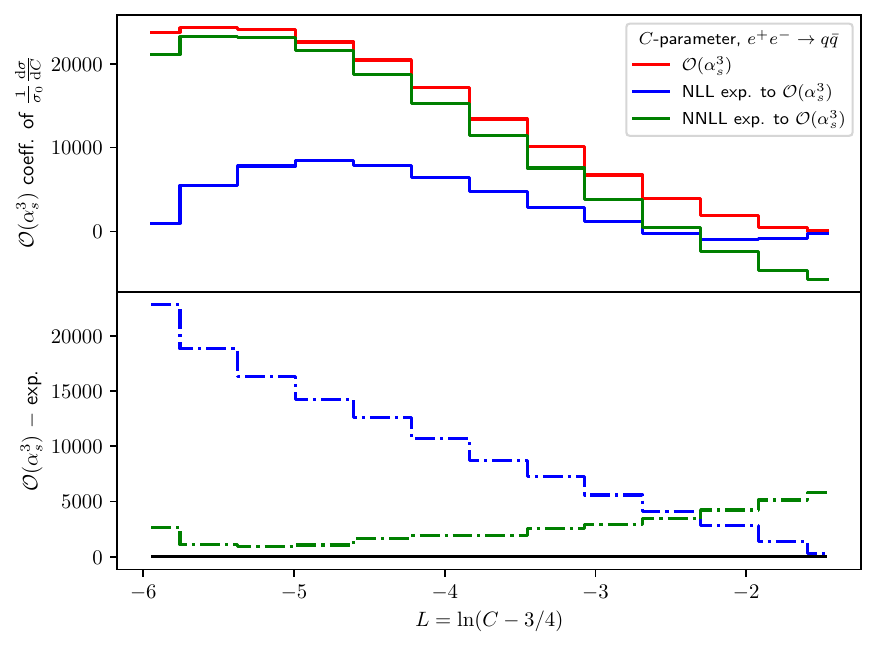}
    \caption{Fixed order and expanded shoulder resummation above the shoulder, and difference between the two in the lower panels, at order $\alpha_s^2$ (left) and order $\alpha_s^3$ (right).}
    \label{fig:as-check}
\end{figure}

\begin{figure}[!htb]
    \centering
    \includegraphics[width=0.5\linewidth]{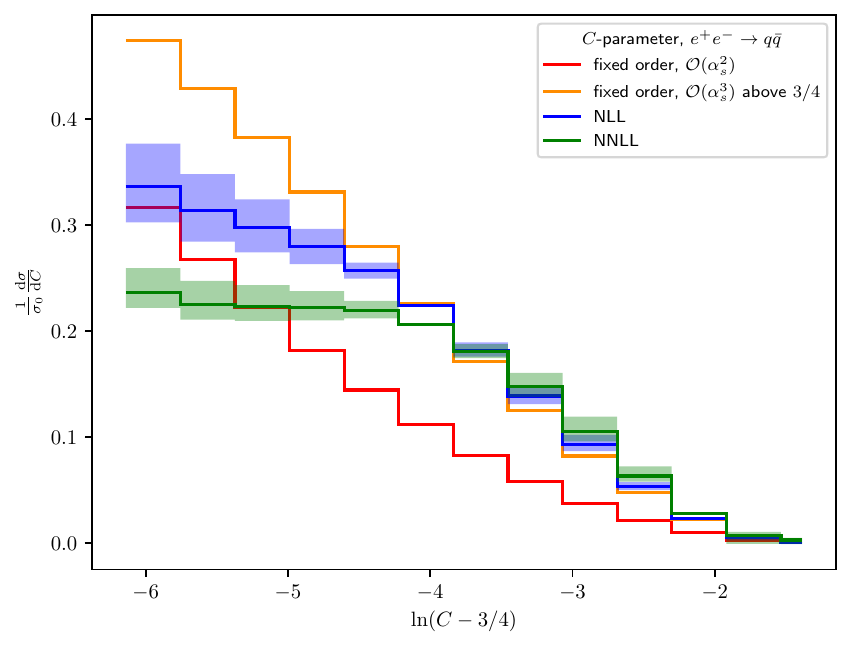}
    \caption{The \cparameter distribution above the shoulder as a function of $\ln(C-3/4)$. Shown are the fixed order results at $\mathcal{O}(\alpha_s^2)$ and $\mathcal{O}(\alpha_s^3)$, and the NLL and NNLL shoulder resummation matched to the $\mathcal{O}(\alpha_s^3)$ calculation. The bands show the variation of $x_L$ by factors of 2.}
    \label{fig:matched}
\end{figure}

We implement the NNLL resummation for the \cparameter and \dparameter in the resummation plugin \cite{Gerwick:2014gya,Baberuxki:2019ifp} to the \sherpa event generator \cite{Sherpa:2024mfk}.
We use the existing interfaces to the matrix element generator \comix \cite{Gleisberg:2008fv} to implement the colour insertion operators and especially the spin correlation term $\delta\mathcal{F}_{\rm rec}^{\rm spin}$ appearing for the \dparameter.
We also use \sherpa as a fixed order Monte Carlo generator, based on tree level matrix elements from \comix and \amegic \cite{Krauss:2001iv}, and their implementation \cite{Gleisberg:2007md} of the Catani-Seymour dipole subtraction method \cite{Catani:1996vz}.
We obtain one-loop matrix elements from the version of \openloops~\cite{Buccioni:2019sur} based on~\cite{Denner:2016kdg,vanHameren:2010cp}.
Above the shoulder, we perform the calculation up to $\mathcal{O}(\alpha_s^3)$ as an NLO calculation on 4-particle final states.
This allows us to test the expansion of the resummation up to that order, as shown in Fig.~\ref{fig:as-check}.
We also show a fixed order calculation as a function of $\ln(C-3/4)$, compared to the fixed-order expansion of the formulae obtained in the previous section.
Starting at $\mathcal{O}(\alpha_s^2)$, at small $c$, the difference between the exact fixed-order and the expansion of the NNLL result approaches the value of the spectrum below the shoulder. More precisely, we fit a function
\begin{equation}
  b - a\sqrt{C-3/4}~,
\end{equation}
with parameters $a$, $b$ to the difference between exact fixed-order and NNLL expanded, and find $b=230.3$ while the $\mathcal{O}(\alpha_s^2)$ coefficient in the last bin below the shoulder comes out as $230.8\pm1.5$.
Both numbers are coefficients of $(\alpha_s/2\pi)^2$ normalised to the Born cross section, and agree with $B_-(3/4)=230\pm10$ from Eq.~(3.11) of~\cite{Catani:1997xc}.
A fit with a quadratic polynomial in $c$, as in \cite{Schwartz:2026ekw}, is also possible.
We find a slightly smaller offset but also a worse fit.
The pure NLL result, without any additional first-order coefficient, is offset by a constant from this value, as expected.
At the next order, the difference between the expansion of the NLL result and the fixed order diverges, corresponding to uncontrolled $\mathcal{O}(\alpha_s^3 L^2)$ and $\mathcal{O}(\alpha_s^3 L)$ terms in the spectrum.
These are included in the NNLL resummation, and we indeed observe a behaviour consistent with only a constant offset $\mathcal{O}(\alpha_s^3)$ to the fixed order.
With the resummation validated against the fixed order as far as it is available, we can match the two to obtain consistent predictions over the full range of $c$ above the shoulder.
We show the resulting distributions in Fig.~\ref{fig:matched}.
The figure shows the full fixed order calculation up to orders $\alpha_s^2$ and $\alpha_s^3$, and the shoulder resummation matched to the $\mathcal{O}(\alpha_s^3)$ calculation.
We note the large effects in going from $\mathcal{O}(\alpha_s^2)$ to $\mathcal{O}(\alpha_s^3)$ fixed order, but also in going from NLL to NNLL.
The effect of varying $x_L$ by factors of 2 up and down is shown by the bands around the resummation.
For $\ln c \lesssim -4$, resummation has a significant effect, regulating the divergence of the fixed order at $C\to 3/4$ and producing a physical distribution that can match onto the calculation below the shoulder.
Above this range, both NLL and NNLL accurate distributions roughly follow the fixed order they are matched to.
Anticipating the next section, we note that the effects of the resummation are restricted to ranges that are not resolved well in any available measurement, i.e. they will be visible only within the bin containing the shoulder at $C=3/4$ itself.

\FloatBarrier

\section{Comparison to data}
\label{sec:data}
\begin{figure}[!htb]
    \centering
    \includegraphics[width=\linewidth]{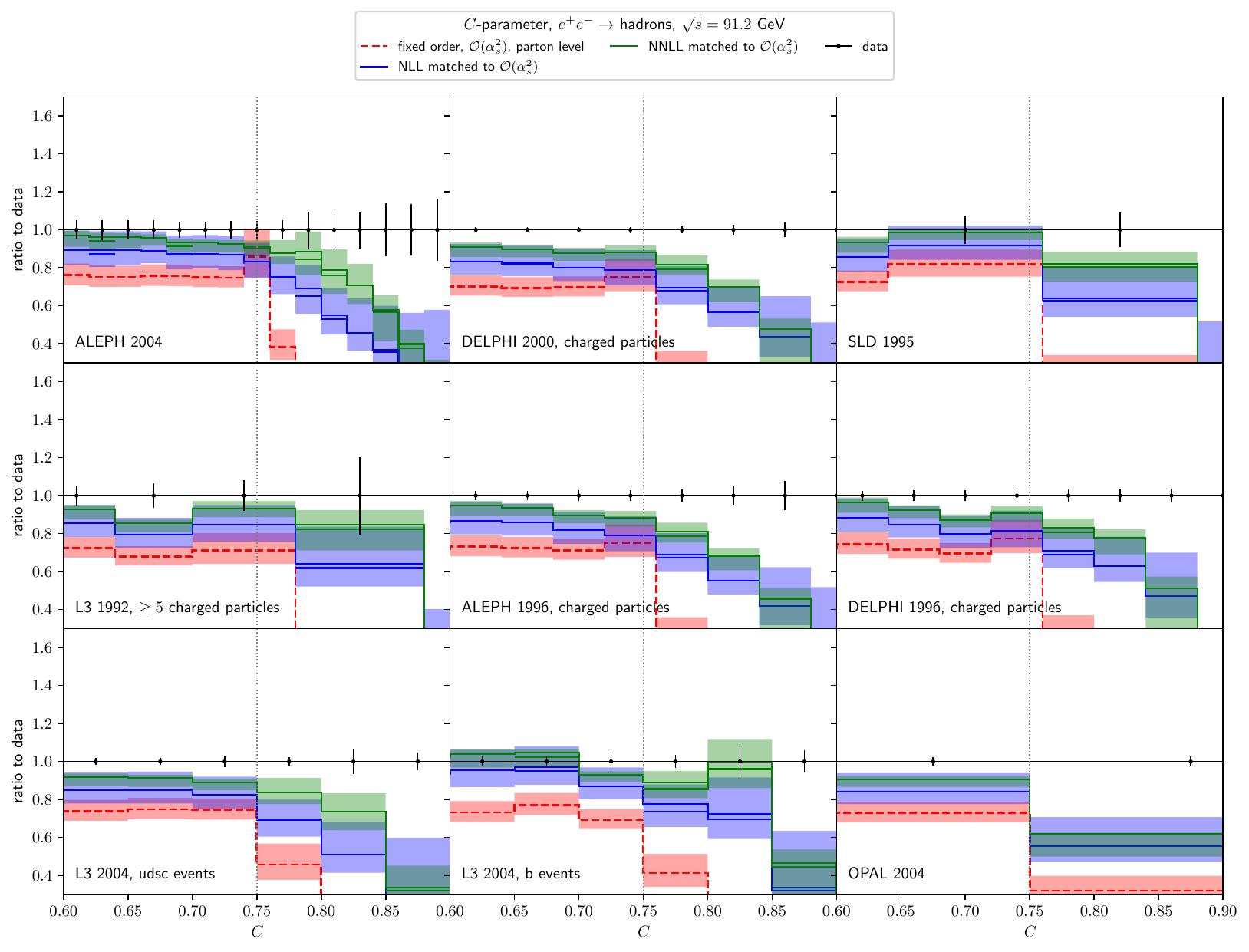}
    \caption{Ratio of our predictions to data from experiments at the Z-pole for the \cparameter around the shoulder at $C=3/4$, which is marked by the dotted line. Shown are the fixed order result at $\mathcal{O}(\alpha_s^2)$ at parton level, and the NLL and NNLL resummation matched to $\mathcal{O}(\alpha_s^2)$ including hadronisation corrections. For the latter, two lines show the spread between the two hadronisation models, which coincide in practice. The bands show the variations of $x_L$ and $\mu_R$ described in the text.}
    \label{fig:data}
\end{figure}
We finally compare our predictions to data from $e^+e^-$ collisions at the Z-pole.
We use $\alpha_s(M_Z)=0.118$ throughout.
For this work, we restrict ourselves to the region immediately around the shoulder.
We choose to show only distributions matched to $\mathcal{O}(\alpha_s^2)$, which can be obtained from a relatively cheap NLO calculation for the 3-jet final state.
Below the shoulder, the \cparameter spectrum is hence NLO+NNLL accurate.
Above the shoulder, the $\mathcal{O}(\alpha_s^3)$ calculation we matched to in the last section would be of the same level of complexity. However, we would have to make an ad-hoc decision how to connect it to the lower accuracy calculation below.
Depending on its details, this decision affects the bin containing the shoulder, which is exactly the one we are interested in, and we hence do not include it in our predictions.
A full $\mathcal{O}(\alpha_s^3)$ calculation would be available with public tools, but we leave it to future work. 

To model non-perturbative effects, we extract transfer matrices from \sherpa \cite{Reichelt:2021svh}.
We use both \sherpa's cluster model~\cite{Winter:2003tt,Chahal:2022rid} as well as the Lund hadronisation model \cite{Andersson:1983ia} implemented in \pythia 8~\cite{Bierlich:2022pfr}.
In the range we consider, we do not observe any significant differences between the corrections obtained from the two models.
Data is available from \alephexp \cite{ALEPH:1996oqp,ALEPH:2003obs}, \delphi \cite{DELPHI:1996sen,DELPHI:2000uri}, \lthree \cite{L3:1992nwf,L3:2004cdh}, \opal \cite{OPAL:2004wof} and \sld \cite{SLD:1994idb}.
The ratios of our predictions to data are all summarised in Fig.~\ref{fig:data}.
In addition to the variation of $x_L$, the uncertainty bands in this figure include a variation of the renormalisation scale $\mu_R$ by factors of 2 up and down around the central choice $\mu_R=M_Z$.
The predictions are shown separately for the two hadronisation models, but the corresponding lines coincide.
The latest measurement from \alephexp \cite{ALEPH:2003obs} has the finest binning around the shoulder.
Still, it does not allow for a fine scan of the resummation effects there.
We note that most analyses have a bin including the shoulder, meaning that the fixed order diverges in the middle of that bin.
The distribution inside the bin, below the shoulder, would connect smoothly to the distribution below its lower edge.
In all cases, the predictions are underestimating the data below the shoulder.
This is set entirely by the treatment of the \cparameter, i.e.~by the fixed order calculation and the resummation around $C\to 0$, as far as it is still active in this range.
Higher order resummation and fixed order would resolve those discrepancies to an extent, although NNLO fixed order does not appear to close the gap entirely \cite{Gehrmann-DeRidder:2007vsv}.
Details of the matching scheme and the treatment of the endpoint in the \cparameter resummation also play a significant role.
In this work, we are focussing on the resummation of the shoulder logarithms and leave a more complete treatment of the full spectrum for future work.
The consequence of this is however that even above the shoulder, the normalisation of the predictions is off relative to data.
The matched distributions significantly improve on the fixed order description, and show a flat behaviour relative to data right above the shoulder.
Including NNLL instead of NLL resummation leads to a further improvement there.
At somewhat higher values, also the matched spectra drop off significantly faster than the data.
This range is not dominated by large logarithms anymore.

\FloatBarrier

\section{Conclusion}
\label{sec:conclusion}
We have presented a calculation of the shoulder region of the \cparameter at NNLL accuracy, matched to an $\mathcal{O}(\alpha_s^2)$ accurate fixed order calculation.
We also validated the resummation and matching with an $\mathcal{O}(\alpha_s^3)$ calculation above the shoulder.
We showed how the resummation emerges from the available \dparameter formulas, without any modifications for the spectrum, and derived an analytic formula for the cumulant using the same ingredients.
Our numerical validation shows that this indeed predicts the logarithms of the first orders in the strong coupling.
Around the shoulder, we compared our predictions to data obtained from measurements at the Z-pole.
Including the resummation improves the behaviour directly above the shoulder, and including NNLL instead of NLL leads to a further improvement.
Neither prediction describes the data well in our setup.
Directly above the shoulder, this is driven by the \cparameter spectrum below the shoulder, which we here just take as NLO+NNLL accurate.
It solely determines the height of the shoulder. Shoulder resummation itself can only cure the behaviour directly above the shoulder.
Far above the shoulder, higher order fixed order calculations would improve the comparison to data.
In future work, we also plan to investigate in more detail the non-perturbative corrections in the three-jet limit \cite{Luisoni:2020efy,Caola:2022vea} and their connection to the four-jet region, while here we used the transfer matrix approach to obtain corrections from Monte Carlo simulations.

\acknowledgments

AB was supported by the Science and Technology Research Council (STFC) under the Consolidated Grants ST/T00102X/1 and ST/C004242/1 (UKRI4242), and thanks
Royal Holloway, University of London for hospitality while this work was completed.
DR's work was supported by the European Union under the HORIZON program in Marie Sk{\l}odowska-Curie project No. 101153541.
During the preparation of this work the authors used Claude Opus 5.5 and Fable 5.2 to aid literature searches, refine arguments, coding tasks and monitor Monte Carlo campaigns. 
After using these tools, the authors reviewed and edited the content as needed and take full responsibility for the content of the published article.

\newpage
\appendix
\section{Resummation Formalism}\label{app:formalism}

\paragraph{Observables and parameters}
Here we collect the formulas we use to resum the \cparameter and the \dparameter.
We always set the resummation scale to the centre-of-mass energy, $\mu_Q=Q$.
For both observables, the effect of a single soft-collinear emission from leg $\ell$ with momentum $k$ is parametrised as
\begin{equation}
  V(k) = g_\ell(\phi)\,d_\ell\left(\frac{k_t^{(\ell)}}{Q}\right)^a e^{-b_\ell\eta^{(\ell)}}~.
\end{equation}
Here $\phi$ is the azimuthal angle of the emission around leg $\ell$, which for the three-parton configuration is measured with respect to the event plane.
The \cparameter is resummed for the two-parton Born configuration $q\bar{q}$, the \dparameter for the three-parton configuration $q\bar{q}g$.
We further introduce
\begin{equation}
  \begin{aligned}
    \ln \tilde{d}_\ell &= \ln d_\ell + \langle\ln g_\ell\rangle_\phi - b_\ell\ln \frac{2E_\ell}{Q} - \ln x_L~,\\
    {\rm Var}_\ell &= \langle \ln^2(d_\ell g_\ell) \rangle_\phi - \langle \ln(d_\ell g_\ell) \rangle_\phi^2~.
  \end{aligned}
\end{equation}
The parameters are
\begin{center}
  \begin{tabular}{l|c|c}
    & \cparameter & \dparameter \\
    \hline
    $a$ & $1$ & $1$ \\
    $b_\ell$ & $1$ & $1$ \\
    $d_\ell$ & $6$ & $54\,\lambda_1\lambda_2$ \\
    $g_\ell(\phi)$ & $1$ & $\sin^2\phi$ \\
    $\langle\ln g_\ell\rangle_\phi$ & $0$ & $-2\ln 2$ \\
    ${\rm Var}_\ell$ & $0$ & $\pi^2/3$ \\
  \end{tabular}
\end{center}
For completeness, the various constants appearing later are
\begin{equation}
  \begin{aligned}
    K^{(1)} &= C_A\Big(\frac{67}{18}-\frac{\pi^2}{6}\Big) - \frac{10}{9} T_Rn_f~, \\
    K^{(2)} &= C_A^2\Big(\frac{245}{24} - \frac{67}{9}\zeta_2 + \frac{11}{6}\zeta_3 + \frac{11}{5}\zeta_2^2\Big) + C_FT_Rn_f\Big(-\frac{55}{12} + 4\zeta_3\Big) \\
    &\quad + C_AT_Rn_f\Big(-\frac{209}{54} + \frac{20}{9}\zeta_2 - \frac{14}{3}\zeta_3\Big) - \frac{4T_R^2n_f^2}{27} \\
    &\quad + \frac{\pi\beta_0}{2}\Big[C_A\Big(\frac{808}{27} - 28\zeta_3\Big) - \frac{224}{27}T_Rn_f\Big]~, \\
    \beta_0 &= \frac{11C_A - 4T_Rn_f}{12\pi}~, \\
    \beta_1 &= \frac{17C_A^2 - 10C_AT_Rn_f - 6C_FT_Rn_f}{24\pi^2}~, \\
    \beta_2 &=\frac{2857C_A^3 + (108C_F^2 - 1230C_FC_A - 2830C_A^2)T_Rn_f + (264C_F + 316C_A)T_R^2n_f^2}{3456\pi^3}~, \\
    B_q &= -\frac{3}{4}~,\qquad B_g = -\frac{\pi\beta_0}{C_A}~,\\
    \gamma_0^{(\ell)} &= 2C_\ell B_\ell~,\qquad \gamma_0^{(q)} = -\frac{3}{2}C_F~,\qquad \gamma_0^{(g)} = -\frac{11C_A - 4T_Rn_f}{6}~,\\
    \gamma_1^{(q)} &= -\frac{C_F}{2}\Big[C_F\Big(\frac34 - \pi^2 + 12\zeta_3\Big) + C_A\Big(\frac{17}{12} + \frac{11\pi^2}{9} - 6\zeta_3\Big) - T_Rn_f\Big(\frac13 + \frac{4\pi^2}{9}\Big)\Big]~,\\
    \gamma_1^{(g)} &= C_FT_Rn_f + \frac{4}{3}C_AT_Rn_f - C_A^2\Big(\frac{8}{3} + 3\zeta_3\Big)~,\\
    C_{\ell\ell'} &= \begin{cases} C_\ell & \text{2 coloured legs} \\ C_F - C_A/2 & \text{3 coloured legs, $\ell,\ell'$ quarks} \\ C_A/2 & \text{3 coloured legs, otherwise} \end{cases}~.
  \end{aligned}
\end{equation}
The general form of the cumulant is
\begin{equation}
  \Sigma(v) = \int {\rm d}\Phi_B\, \frac{{\rm d}\sigma_B}{{\rm d}\Phi_B}\, e^{-R(v)}\mathcal{F}(v)~,
\end{equation}
with
\begin{equation}
  \begin{aligned}
    \mathcal{F}(v) &= \mathcal{F}_{\rm NLL}(v)\left[1+\frac{\alpha_s}{2\pi}\left(H^{(1)}+C_{\rm hc}^{(1)}(\lambda)\right)\right]\\
    &\quad +\frac{\alpha_s}{\pi}\left[\delta \mathcal{F}_{\rm sc} + \delta \mathcal{F}_{\rm hc} + \delta \mathcal{F}_{\rm rec} + \delta \mathcal{F}_{\rm wa} + \Delta \mathcal{F}_{\rm wa} + \delta \mathcal{F}_{\rm correl} + \delta \mathcal{F}_{\rm rec}^{\rm spin}\right]~.
  \end{aligned}
\end{equation}

\paragraph{Radiator}
The radiator is given by
\begin{equation}
  \begin{aligned}
    R &= \sum_\ell \left(R_\ell+\delta R_\ell\right) \\
    &\quad + 2\sum_{i<j} C_{ij}\Big[T\Big(\frac{\lambda}{a}\Big)\,\ell_{ij} + W_i\big(\lambda,\ell_{ij},\tilde d_i\big) + W_j\big(\lambda,\ell_{ij},\tilde d_j\big)\Big]~,\\
    R_\ell &= C_\ell\Big[\, r_1(\lambda) + r_2(\lambda) + \ln\tilde d_\ell\, r_1'(\lambda) + B_\ell\, T\!\Big(\frac{\lambda}{a+b_\ell}\Big)\Big]~, \\
    \delta R_\ell &= C_\ell\frac{\alpha_s}{\pi}\big[r_{3,\ell}(\lambda) + \delta r_{3,\ell}(\lambda)\big] - \frac{\alpha_s}{\pi}h_{3,\ell}(\lambda) \\
    &\quad + 2C_\ell\Big[\Delta R'_{{\rm NNLL},\ell} \ln\tilde d_\ell + R''_\ell\,\frac{\ln^2\tilde d_\ell+{\rm Var}_\ell}{2}\Big]~.
  \end{aligned}
\end{equation}
The second sum runs over all pairs of legs, with $\ell_{ij}=\ln(Q_{ij}/Q)$ and $Q_{ij}^2=(p_i+p_j)^2$.
The $R_\ell$ term is just the usual \caesar one, Eq.~(2.19) of~\cite{Banfi:2004yd}, including the definitions of $r_1$, $r_2$ and $T$ in Eqs.~(2.21) and~(2.22) there, and we do not repeat the formulas here.
The NNLL corrections $r_{3,\ell}$, $\delta r_{3,\ell}$ and $h_{3,\ell}$ were derived for quark legs in Eqs.~(3.26)--(3.28) and~(3.30) of~\cite{Banfi:2018mcq}, where the first two are called $g_3$ and $\delta g_3$ and include a corresponding colour factor.
Note that the first term of $g_3$ there contains the factor $a^2(a+b_\ell+2\lambda)$, where we use $a^2(a+b_\ell-2\lambda)$ in agreement with Eq.~(3.50) of~\cite{Arpino:2019ozn}.
The extension to gluon legs, in particular $\gamma_1^{(g)}$, is taken from Eq.~(3.61) of~\cite{Arpino:2019ozn}.
The only addition here is the restoration of the dependence on $\mu_R$,
\begin{equation}
  \begin{aligned}
    r_{3,\ell}(\lambda) &= -\frac12\Big[\Big(K^{(1)} + 2\pi\beta_0\ln\frac{\mu_R^2}{Q^2}\Big) \\
      &\qquad\times\frac{\beta_1\big(a^2(a+b_\ell-2\lambda)\ln(1-\frac{2\lambda}{a}) - (a+b_\ell)^2(a-2\lambda)\ln(1-\frac{2\lambda}{a+b_\ell}) + 6b_\ell\lambda^2\big)}{2\pi b_\ell\beta_0^3(a-2\lambda)(a+b_\ell-2\lambda)} \\
      &\quad + \frac{\beta_1^2(a+b_\ell)^2(a-2\lambda)\ln^2(1-\frac{2\lambda}{a+b_\ell}) - 4b_\ell\lambda^2(\beta_0\beta_2+\beta_1^2)}{2b_\ell\beta_0^4(a-2\lambda)(a+b_\ell-2\lambda)} \\
      &\quad - \frac{a\ln(1-\frac{2\lambda}{a})\big(2\beta_0\beta_2(a-2\lambda) + a\beta_1^2\ln(1-\frac{2\lambda}{a}) + 4\beta_1^2\lambda\big)}{2b_\ell\beta_0^4(a-2\lambda)} \\
      &\quad + \frac{(a+b_\ell)\ln(1-\frac{2\lambda}{a+b_\ell})\big(\beta_0\beta_2(a+b_\ell-2\lambda) + 2\beta_1^2\lambda\big)}{b_\ell\beta_0^4(a+b_\ell-2\lambda)} \\
      &\quad - \Big(K^{(2)} + 4\pi\beta_0K^{(1)}\ln\frac{\mu_R^2}{Q^2} + 4\pi^2\beta_0^2\ln^2\frac{\mu_R^2}{Q^2} + 4\pi^2\beta_1\ln\frac{\mu_R^2}{Q^2}\Big) \\
      &\qquad\times\frac{\lambda^2}{2\pi^2\beta_0^2(a-2\lambda)(a+b_\ell-2\lambda)}\Big]~, \\
    \delta r_{3,\ell}(\lambda) &= \zeta_2\,\frac{\lambda}{a+b_\ell-2\lambda}~,\\
    h_{3,\ell}(\lambda) &= \gamma_0^{(\ell)}\,\frac{\beta_1\big[(a+b_\ell)\ln(1-\frac{2\lambda}{a+b_\ell}) + 2\lambda\big]}{2\beta_0^2(a+b_\ell-2\lambda)} - \gamma_1^{(\ell)}\,\frac{\lambda}{2\pi\beta_0(a+b_\ell-2\lambda)} \\
      &\quad - \gamma_0^{(\ell)}\ln\frac{\mu_R^2}{Q^2}\,\frac{\lambda}{a+b_\ell-2\lambda}~.
\end{aligned}
\end{equation}
\begin{equation}
  \begin{aligned}
    \Delta R'_{{\rm NNLL},\ell} = \frac{\alpha_s}{\pi^2\beta_0^2\,b_\ell(a-2\lambda)(a+b_\ell-2\lambda)}\Big[\,&\frac{1}{2}\Big(K^{(1)} + 2\pi\beta_0\ln\frac{\mu_R^2}{Q^2}\Big)\beta_0b_\ell\lambda - \pi\beta_1b_\ell\lambda \\
      &- \frac{\pi}{2}a(a+b_\ell-2\lambda)\beta_1\ln\Big(1-\frac{2\lambda}{a}\Big) \\
      &+ \frac{\pi}{2}(a+b_\ell)(a-2\lambda)\beta_1\ln\Big(1-\frac{2\lambda}{a+b_\ell}\Big)\Big]~.
  \end{aligned}
\end{equation}
This corresponds to Eq.~(3.32) of~\cite{Banfi:2018mcq}, where it is called $R'_{{\rm NNLL},\ell}$ and includes a factor $2C_\ell$, again with the dependence on $\mu_R$ restored.
The dipole term in the radiator corresponds to the soft function of Eq.~(2.61) of~\cite{Banfi:2004yd}.
For two and three legs its colour structure is trivial, $\mathbf{T}_i\cdot\mathbf{T}_j=-C_{ij}$, and it can be written as part of the exponent.
Its first term is already present at NLL, and the new function at NNLL is
\begin{equation}
  \begin{aligned}
    W_\ell(\lambda,L,d) &= \frac{\alpha_s}{2\pi}\Big[\frac{K^{(1)}\beta_0\lambda - \pi a\beta_1\ln(1-\tfrac{2\lambda}{a}) - 2\pi\beta_1\lambda + 2\pi\beta_0^2 \ln d}{\pi\beta_0^2 (a-2\lambda)} \\
    &\quad + \frac{2\lambda\ln(\mu_R^2/Q^2)}{a-2\lambda}\Big] L + \frac{\alpha_s}{2\pi}\frac{a+b_\ell-2\lambda}{a-2\lambda} L^2~.
  \end{aligned}
\end{equation}
In terms of the functions of~\cite{Arpino:2019ozn}, see Eqs.~(3.41) and~(3.45) there, and for $\mu_R=Q$, it is assembled as
\begin{equation}
  \begin{aligned}
    W_\ell(\lambda, \ell_{ij}, \tilde d_\ell) &= -\frac{\alpha_s}{\pi}\,\mathfrak g_3^{(\ell)}(\lambda,Q_{ij}) + \Delta R'_{{\rm NNLL},\ell}\,\big(\ln\tilde d^{(ij)}_\ell - \ln\tilde d_\ell\big) \\
    &\quad + \frac{1}{2}R''_\ell\,\big(\ln^2\tilde d^{(ij)}_\ell - \ln^2\tilde d_\ell\big) - 2\lambda\,\ell_{ij}\,R''_\ell\,\ln\tilde d^{(ij)}_\ell~,
  \end{aligned}
\end{equation}
where $\ln\tilde d^{(ij)}_\ell = \ln\tilde d_\ell + (a+b_\ell)\,\ell_{ij}$ corresponds to $\langle\ln(d^{(ij)}_\ell g_\ell)\rangle$ in Eq.~(3.33) of~\cite{Arpino:2019ozn}, and
\begin{equation}
  \begin{aligned}
    R'_{{\rm NLL},\ell} &= -\frac{{\rm d}}{{\rm d}\lambda}\big(\lambda\, g_1^{(\ell)}\big)~, \\
    \Delta R'_{{\rm NNLL},\ell} &= -\alpha_s\beta_0\,\frac{{\rm d}g_2^{(\ell)}}{{\rm d}\lambda}~, \\
    R''_{\ell} &= -\alpha_s\beta_0\Big(2\frac{{\rm d}g_1^{(\ell)}}{{\rm d}\lambda} + \lambda\,\frac{{\rm d}^2g_1^{(\ell)}}{{\rm d}\lambda^2}\Big)~.
  \end{aligned}
\end{equation}

\paragraph{Multiplicative constants}
Following Eqs.~(3.103) and~(3.104) of~\cite{Arpino:2019ozn}, the constants multiplying the NLL $\mathcal{F}$ are given by
\begin{equation}
  C^{(1)}_{\rm hc}(\lambda) = \sum_\ell \frac{C^{(1)}_{{\rm hc},\ell}}{1-\frac{2\lambda}{a+b_\ell}}~,
\end{equation}
with
\begin{equation}
  C^{(1)}_{{\rm hc},\ell} = \begin{cases} C_\ell\Big(\dfrac72\,\dfrac{b_\ell}{a+b_\ell} + \dfrac{3\ln\tilde d_\ell}{a+b_\ell} + \dfrac12\Big) & \text{quark} \\[8pt] \Big(\dfrac{67}{18}C_A - \dfrac{13}{9}T_Rn_f\Big)\dfrac{b_\ell}{a+b_\ell} + \Big(\dfrac{11}{3}C_A - \dfrac43T_Rn_f\Big)\dfrac{\ln\tilde d_\ell}{a+b_\ell} + \dfrac{T_Rn_f}{3} & \text{gluon} \end{cases}~,
\end{equation}
and
\begin{equation}
  H^{(1)} = V - \mathbf{I}~,
\end{equation}
where the virtual correction $V$ in practice is the output from \openloops, and we have suppressed terms needed to switch to other conventions for $\mathcal{O}(\epsilon)$ prefactors.
The integrated subtraction term effectively produced by the resummation is
\begin{equation}
  \mathbf{I} = -\sum_\ell\Big[\sum_{\ell'\neq \ell} C_{\ell\ell'}\Big(\frac{1}{\epsilon^2} + \frac{1}{\epsilon}\ln\frac{\mu_R^2}{Q_{\ell\ell'}^2} + \frac12\ln^2\frac{\mu_R^2}{Q_{\ell\ell'}^2}\Big) - \gamma_0^{(\ell)}\Big(\frac1\epsilon + \ln\frac{\mu_R^2}{Q^2}\Big)\Big]~,
\end{equation}
with $Q_{\ell\ell'}^2 = (p_\ell+p_{\ell'})^2$.

\paragraph{Corrections to $\mathcal{F}$}
The corrections $\delta\mathcal{F}_{\rm sc}$, $\delta\mathcal{F}_{\rm hc}$, $\delta\mathcal{F}_{\rm rec}$, $\delta\mathcal{F}_{\rm wa}$ and $\delta\mathcal{F}_{\rm correl}$ are defined in~\cite{Banfi:2014sua,Banfi:2016zlc}, with closed forms for additive observables given in Eqs.~(C.7), (C.19), (C.14) and (C.23) of~\cite{Banfi:2014sua}.
With
\begin{equation}
  \begin{aligned}
    R' &= \sum_\ell 2C_\ell R'_{{\rm NLL},\ell}~,\\
    \delta R'_{\rm NNLL} &= \sum_\ell 2C_\ell\Big[\Delta R'_{{\rm NNLL},\ell} + R''_\ell\,\ln\tilde d_\ell\Big]~,\\
    R'' &= \sum_\ell 2C_\ell R''_\ell~,
  \end{aligned}
\end{equation}
and the NLL function for additive observables,
\begin{equation}
  \mathcal{F}_{\rm NLL} = \frac{e^{-\gamma_E R'}}{\Gamma(1+R')}~,
\end{equation}
we have for \cparameter
\begin{equation}
\begin{aligned}
\delta\mathcal{F}_{\rm sc} &= -\frac{\pi}{\alpha_s}\,\mathcal{F}_{\rm NLL}\Big[\delta R'_{\rm NNLL}\,\big(\psi^{(0)}(1+R') + \gamma_E\big) \\
&\quad + \frac{R''}{2}\Big(\big(\psi^{(0)}(1+R') + \gamma_E\big)^2 - \psi^{(1)}(1+R') + \zeta_2\Big)\Big]~, \\
\delta\mathcal{F}_{\rm hc} &= -\mathcal{F}_{\rm NLL}\,\big(\psi^{(0)}(1+R') + \gamma_E\big)\sum_\ell \frac{\gamma_0^{(\ell)}}{2(1-\lambda)}~, \\
\delta\mathcal{F}_{\rm rec} &= \mathcal{F}_{\rm NLL}\sum_\ell \frac{1}{2(1-\lambda)}\begin{cases} C_F\Big(\frac{5}{4} - \frac{\pi^2}{3}\Big) & \ell = q,\bar q \\ C_A\Big(\frac{67}{36} - \frac{\pi^2}{3}\Big) - \frac{13}{18}T_Rn_f & \ell = g \end{cases}~, \\
\delta\mathcal{F}_{\rm wa} &= \mathcal{F}_{\rm NLL}\sum_\ell \frac{C_\ell\,\zeta_2}{2(1-2\lambda)}~, \\
\Delta\mathcal{F}_{\rm wa} &= 0~, \\
\delta\mathcal{F}_{\rm correl} &= -\mathcal{F}_{\rm NLL}\,\frac{\lambda R''}{2\beta_0\alpha_s}\,\zeta_2\Big(\pi\beta_0 - \frac{11}{6}C_A + \frac{2}{3}T_Rn_f\Big)~, \\
\delta\mathcal{F}^{\rm spin}_{\rm rec} &= 0~,
\end{aligned}
\end{equation}
where $\delta\mathcal{F}_{\rm correl}$ follows the convention of Eqs.~(4.25) and~(4.27) of~\cite{Banfi:2018mcq}.
For \dparameter, the closed forms for additive observables are given in Eqs.~(3.119), (3.127), (3.124) and (3.126) of~\cite{Arpino:2019ozn}, where also $\Delta\mathcal{F}_{\rm wa}$ and $\delta\mathcal{F}_{\rm rec}^{\rm spin}$ (called $\Delta\mathcal{F}_{\rm rec}$ there) were introduced in Eqs.~(3.92) and~(3.112).
The explicit results for $\delta\mathcal{F}_{\rm rec}$, $\delta\mathcal{F}_{\rm rec}^{\rm spin}$ and $\delta\mathcal{F}_{\rm wa}$ correspond to Eqs.~(4.17), (4.18) and (4.22) there, and the numerical coefficients in $\delta\mathcal{F}_{\rm correl}$ are taken from Eqs.~(4.25)--(4.26).
The additional $\pi\beta_0\zeta_2$ term is due to a known convention mismatch between~\cite{Arpino:2019ozn} and~\cite{Banfi:2018mcq}.
We have
\begin{equation}
\begin{aligned}
\delta\mathcal{F}_{\rm sc} &= -\frac{\pi}{\alpha_s}\,\mathcal{F}_{\rm NLL}\Big[\delta R'_{\rm NNLL}\,\big(\psi^{(0)}(1+R') + \gamma_E\big) \\
&\quad + \frac{R''}{2}\Big(\big(\psi^{(0)}(1+R') + \gamma_E\big)^2 - \psi^{(1)}(1+R') + \zeta_2\Big)\Big]~, \\
\delta\mathcal{F}_{\rm hc} &= -\mathcal{F}_{\rm NLL}\,\big(\psi^{(0)}(1+R') + \gamma_E\big)\sum_\ell \frac{\gamma_0^{(\ell)}}{2(1-\lambda)}~, \\
\delta\mathcal{F}_{\rm rec} &= \mathcal{F}_{\rm NLL}\sum_\ell \frac{1}{2(1-\lambda)}\begin{cases} C_F\Big(\frac{5}{4} - \frac{\pi^2}{3}\Big) & \ell = q,\bar q \\ C_A\Big(\frac{67}{36} - \frac{\pi^2}{3}\Big) - \frac{13}{18}T_Rn_f & \ell = g \end{cases}~, \\
\delta\mathcal{F}_{\rm wa} &= \mathcal{F}_{\rm NLL}\,\frac{2}{1-2\lambda}\sum_{i<j}C_{ij}\,I_{\rm wa}(x_i,x_j)~, \\
\Delta\mathcal{F}_{\rm wa} &= -\mathcal{F}_{\rm NLL}\,\big(\psi^{(0)}(1+R') + \gamma_E\big)\,\frac{4}{1-2\lambda}\sum_{i<j}C_{ij}\,\ell_{ij}~, \\
\delta\mathcal{F}_{\rm correl} &= -\mathcal{F}_{\rm NLL}\,\frac{\lambda R''}{2\beta_0\alpha_s}\,\big(\pi\beta_0\zeta_2 + 1.8139\,C_A + 1.1562\,n_f\big)~, \\
\delta\mathcal{F}^{\rm spin}_{\rm rec} &= \mathcal{F}_{\rm NLL}\,\frac{1}{3(1-\lambda)}\Big(\frac{C_A}{2} - T_Rn_f\Big){\rm Tr}[\rho_g\,M_D]~.
\end{aligned}
\end{equation}
Here $x_i=2E_i/Q$ are the energy fractions of the Born partons. Further,
\begin{equation}
  \begin{aligned}
    I_{\rm wa}(x_i,x_j) &= \eta_0^2 + 2\int_0^\infty{\rm d}\eta\,\Big[\ln\Big(\cosh\eta + \sqrt{\cosh^2\eta - c^2}\Big) - \eta\Big]~,\\
    \eta_0 &= \frac12\ln\frac{x_i}{x_j}~,\qquad c^2 = \frac{(1-x_i)(1-x_j)}{x_ix_j}~,
  \end{aligned}
\end{equation}
and
\begin{equation}
    \big\langle{\rm Tr}[\rho_g\,M_D]\big\rangle = \frac{x_1+x_2-1}{x_1^2+x_2^2}
\end{equation}
is the averaged trace over the spin density $\rho_g$ times an observable-dependent tensor. 
For \dparameter we have the analytic average, see \cite{Arpino:2019ozn}.
In practice, we have automated the construction of $\rho_g$ based on spin-correlated amplitudes from \comix.


\bibliographystyle{JHEP}
\bibliography{biblio}

\providecommand{\href}[2]{#2}\begingroup\raggedright\begin{thebibliography}{10}

\bibitem{Brandt:1964sa}
S.~Brandt, C.~Peyrou, R.~Sosnowski and A.~Wr{\'o}blewski, \emph{{The Principal
  axis of jets. An Attempt to analyze high-energy collisions as two-body
  processes}}, \href{https://doi.org/10.1016/0031-9163(64)91176-X}{\emph{Phys.
  Lett.} {\bfseries 12} (1964) 57}.

\bibitem{Farhi:1977sg}
E.~Farhi, \emph{{A QCD Test for Jets}},
  \href{https://doi.org/10.1103/PhysRevLett.39.1587}{\emph{Phys. Rev. Lett.}
  {\bfseries 39} (1977) 1587}.

\bibitem{Clavelli:1981yh}
L.~Clavelli and D.~Wyler, \emph{{Kinematical Bounds on Jet Variables and the
  Heavy Jet Mass Distribution}},
  \href{https://doi.org/10.1016/0370-2693(81)90248-3}{\emph{Phys. Lett. B}
  {\bfseries 103} (1981) 383}.

\bibitem{Rakow:1981qn}
P.E.L.~Rakow and B.R.~Webber, \emph{{Transverse Momentum Moments of Hadron
  Distributions in {QCD} Jets}},
  \href{https://doi.org/10.1016/0550-3213(81)90286-8}{\emph{Nucl. Phys. B}
  {\bfseries 191} (1981) 63}.

\bibitem{Catani:1992jc}
S.~Catani, G.~Turnock and B.R.~Webber, \emph{{Jet broadening measures in $e^{+}
  e^{-}$ annihilation}},
  \href{https://doi.org/10.1016/0370-2693(92)91565-Q}{\emph{Phys. Lett. B}
  {\bfseries 295} (1992) 269}.

\bibitem{Parisi:1978eg}
G.~Parisi, \emph{{Super Inclusive Cross-Sections}},
  \href{https://doi.org/10.1016/0370-2693(78)90061-8}{\emph{Phys. Lett. B}
  {\bfseries 74} (1978) 65}.

\bibitem{Donoghue:1979vi}
J.F.~Donoghue, F.E.~Low and S.-Y.~Pi, \emph{{Tensor Analysis of Hadronic Jets
  in Quantum Chromodynamics}},
  \href{https://doi.org/10.1103/PhysRevD.20.2759}{\emph{Phys. Rev. D}
  {\bfseries 20} (1979) 2759}.

\bibitem{Ellis:1980wv}
R.K.~Ellis, D.A.~Ross and A.E.~Terrano, \emph{{The Perturbative Calculation of
  Jet Structure in $e^+e^-$ Annihilation}},
  \href{https://doi.org/10.1016/0550-3213(81)90165-6}{\emph{Nucl. Phys. B}
  {\bfseries 178} (1981) 421}.

\bibitem{Becher:2008cf}
T.~Becher and M.D.~Schwartz, \emph{{A precise determination of $\alpha_s$ from
  LEP thrust data using effective field theory}},
  \href{https://doi.org/10.1088/1126-6708/2008/07/034}{\emph{JHEP} {\bfseries
  07} (2008) 034} [\href{https://arxiv.org/abs/0803.0342}{{\ttfamily
  0803.0342}}].

\bibitem{Abbate:2010xh}
R.~Abbate, M.~Fickinger, A.H.~Hoang, V.~Mateu and I.W.~Stewart, \emph{{Thrust
  at $N^{3}LL$ with Power Corrections and a Precision Global Fit for
  $\alpha_{s}(mZ)$}},
  \href{https://doi.org/10.1103/PhysRevD.83.074021}{\emph{Phys. Rev. D}
  {\bfseries 83} (2011) 074021}
  [\href{https://arxiv.org/abs/1006.3080}{{\ttfamily 1006.3080}}].

\bibitem{Gehrmann:2012sc}
T.~Gehrmann, G.~Luisoni and P.F.~Monni, \emph{{Power corrections in the
  dispersive model for a determination of the strong coupling constant from the
  thrust distribution}},
  \href{https://doi.org/10.1140/epjc/s10052-012-2265-x}{\emph{Eur. Phys. J. C}
  {\bfseries 73} (2013) 2265}
  [\href{https://arxiv.org/abs/1210.6945}{{\ttfamily 1210.6945}}].

\bibitem{Hoang:2015hka}
A.H.~Hoang, D.W.~Kolodrubetz, V.~Mateu and I.W.~Stewart, \emph{{Precise
  determination of $\alpha_s$ from the $C$-parameter distribution}},
  \href{https://doi.org/10.1103/PhysRevD.91.094018}{\emph{Phys. Rev. D}
  {\bfseries 91} (2015) 094018}
  [\href{https://arxiv.org/abs/1501.04111}{{\ttfamily 1501.04111}}].

\bibitem{Abbate:2012jh}
R.~Abbate, M.~Fickinger, A.H.~Hoang, V.~Mateu and I.W.~Stewart,
  \emph{{Precision Thrust Cumulant Moments at $N^3$LL}},
  \href{https://doi.org/10.1103/PhysRevD.86.094002}{\emph{Phys. Rev. D}
  {\bfseries 86} (2012) 094002}
  [\href{https://arxiv.org/abs/1204.5746}{{\ttfamily 1204.5746}}].

\bibitem{dEnterria:2022hzv}
D.~d'Enterria et~al., \emph{{The strong coupling constant: state of the art and
  the decade ahead}}, \href{https://doi.org/10.1088/1361-6471/ad1a78}{\emph{J.
  Phys. G} {\bfseries 51} (2024) 090501}
  [\href{https://arxiv.org/abs/2203.08271}{{\ttfamily 2203.08271}}].

\bibitem{Buckley:2009bj}
A.~Buckley, H.~Hoeth, H.~Lacker, H.~Schulz and J.E.~von Seggern,
  \emph{{Systematic event generator tuning for the LHC}},
  \href{https://doi.org/10.1140/epjc/s10052-009-1196-7}{\emph{Eur. Phys. J. C}
  {\bfseries 65} (2010) 331} [\href{https://arxiv.org/abs/0907.2973}{{\ttfamily
  0907.2973}}].

\bibitem{Skands:2014pea}
P.~Skands, S.~Carrazza and J.~Rojo, \emph{{Tuning PYTHIA 8.1: the Monash 2013
  Tune}}, \href{https://doi.org/10.1140/epjc/s10052-014-3024-y}{\emph{Eur.
  Phys. J. C} {\bfseries 74} (2014) 3024}
  [\href{https://arxiv.org/abs/1404.5630}{{\ttfamily 1404.5630}}].

\bibitem{Knobbe:2023njd}
M.~Knobbe, F.~Krauss, D.~Reichelt and S.~Schumann, \emph{{Measuring hadronic
  Higgs boson branching ratios at future lepton colliders}},
  \href{https://doi.org/10.1140/epjc/s10052-024-12430-4}{\emph{Eur. Phys. J. C}
  {\bfseries 84} (2024) 83} [\href{https://arxiv.org/abs/2306.03682}{{\ttfamily
  2306.03682}}].

\bibitem{AlKadhim:2025npf}
A.~Al~Kadhim, H.B.~Prosper and S.~Mrenna, \emph{{Bayesian optimization of
  pythia8 tunes}}, \href{https://doi.org/10.1103/1hn2-hz4q}{\emph{Phys. Rev. D}
  {\bfseries 112} (2025) 056012}
  [\href{https://arxiv.org/abs/2505.11675}{{\ttfamily 2505.11675}}].

\bibitem{Divisova:2025xqp}
M.~Divi{\v{s}}ov{\'a}, M.~My{\v{s}}ka, P.~Sarmah and A.~Si{\'o}dmok,
  \emph{{Herwig 7 with the Lund string model: tuning and comparative
  hadronization studies}},
  \href{https://doi.org/10.1140/epjc/s10052-025-15182-x}{\emph{Eur. Phys. J. C}
  {\bfseries 86} (2026) 3} [\href{https://arxiv.org/abs/2509.02348}{{\ttfamily
  2509.02348}}].

\bibitem{Iskauskas:2026rxi}
A.~Iskauskas, M.~Knobbe, F.~Krauss and S.~Schumann, \emph{{Robust calibration
  of non-perturbative models with history matching}},
  \href{https://doi.org/10.1007/JHEP08(2026)066}{\emph{JHEP} {\bfseries 08}
  (2026) 066} [\href{https://arxiv.org/abs/2602.22324}{{\ttfamily
  2602.22324}}].

\bibitem{Masouminia:2026nvg}
M.R.~Masouminia, M.H.~Seymour and S.~Sule, \emph{{Testing and tuning the
  interleaved QCD+QED+EW angular-ordered shower in Herwig 7}},
  \href{https://arxiv.org/abs/2611.36403}{{\ttfamily 2611.36403}}.

\bibitem{Gao:2016jcm}
J.~Gao, \emph{{Probing light-quark Yukawa couplings via hadronic event shapes
  at lepton colliders}},
  \href{https://doi.org/10.1007/JHEP01(2018)038}{\emph{JHEP} {\bfseries 01}
  (2018) 038} [\href{https://arxiv.org/abs/1608.01746}{{\ttfamily
  1608.01746}}].

\bibitem{Catani:1991bd}
S.~Catani, G.~Turnock and B.R.~Webber, \emph{{Heavy jet mass distribution in
  $e^+e^-$ annihilation}},
  \href{https://doi.org/10.1016/0370-2693(91)91845-M}{\emph{Phys. Lett. B}
  {\bfseries 272} (1991) 368}.

\bibitem{Catani:1991kz}
S.~Catani, G.~Turnock, B.R.~Webber and L.~Trentadue, \emph{{Thrust distribution
  in $e^+e^-$ annihilation}},
  \href{https://doi.org/10.1016/0370-2693(91)90494-B}{\emph{Phys. Lett. B}
  {\bfseries 263} (1991) 491}.

\bibitem{Catani:1992ua}
S.~Catani, L.~Trentadue, G.~Turnock and B.R.~Webber, \emph{{Resummation of
  large logarithms in $e^+e^-$ event shape distributions}},
  \href{https://doi.org/10.1016/0550-3213(93)90271-P}{\emph{Nucl. Phys. B}
  {\bfseries 407} (1993) 3}.

\bibitem{Catani:1998sf}
S.~Catani and B.R.~Webber, \emph{{Resummed C parameter distribution in $e^+e^-$
  annihilation}},
  \href{https://doi.org/10.1016/S0370-2693(98)00359-1}{\emph{Phys. Lett. B}
  {\bfseries 427} (1998) 377}
  [\href{https://arxiv.org/abs/hep-ph/9801350}{{\ttfamily hep-ph/9801350}}].

\bibitem{Banfi:2014sua}
A.~Banfi, H.~McAslan, P.F.~Monni and G.~Zanderighi, \emph{{A general method for
  the resummation of event-shape distributions in $e^{+} e^{-}$ annihilation}},
  \href{https://doi.org/10.1007/JHEP05(2015)102}{\emph{JHEP} {\bfseries 05}
  (2015) 102} [\href{https://arxiv.org/abs/1412.2126}{{\ttfamily 1412.2126}}].

\bibitem{Banfi:2018mcq}
A.~Banfi, B.K.~El-Menoufi and P.F.~Monni, \emph{{The Sudakov radiator for jet
  observables and the soft physical coupling}},
  \href{https://doi.org/10.1007/JHEP01(2019)083}{\emph{JHEP} {\bfseries 01}
  (2019) 083} [\href{https://arxiv.org/abs/1807.11487}{{\ttfamily
  1807.11487}}].

\bibitem{Chien:2010kc}
Y.-T.~Chien and M.D.~Schwartz, \emph{{Resummation of heavy jet mass and
  comparison to LEP data}},
  \href{https://doi.org/10.1007/JHEP08(2010)058}{\emph{JHEP} {\bfseries 08}
  (2010) 058} [\href{https://arxiv.org/abs/1005.1644}{{\ttfamily 1005.1644}}].

\bibitem{Hoang:2014wka}
A.H.~Hoang, D.W.~Kolodrubetz, V.~Mateu and I.W.~Stewart, \emph{{$C$-parameter
  distribution at N$^3$LL' including power corrections}},
  \href{https://doi.org/10.1103/PhysRevD.91.094017}{\emph{Phys. Rev. D}
  {\bfseries 91} (2015) 094017}
  [\href{https://arxiv.org/abs/1411.6633}{{\ttfamily 1411.6633}}].

\bibitem{Abreu:2026kjj}
S.~Abreu, L.~Buonocore, E.P.~Byrne, J.Y.~Eicher, J.R.~Gaunt, M.~Marcoli et~al.,
  \emph{{The C-parameter in $e^+e^-$ at N$^4$LL+$O(\alpha_s^3)$}},
  \href{https://arxiv.org/abs/2612.15376}{{\ttfamily 2612.15376}}.

\bibitem{Catani:1997xc}
S.~Catani and B.R.~Webber, \emph{{Infrared safe but infinite: Soft gluon
  divergences inside the physical region}},
  \href{https://doi.org/10.1088/1126-6708/1997/10/005}{\emph{JHEP} {\bfseries
  10} (1997) 005} [\href{https://arxiv.org/abs/hep-ph/9710333}{{\ttfamily
  hep-ph/9710333}}].

\bibitem{Bhattacharya:2022dtm}
A.~Bhattacharya, M.D.~Schwartz and X.~Zhang, \emph{{Sudakov shoulder
  resummation for thrust and heavy jet mass}},
  \href{https://doi.org/10.1103/PhysRevD.106.074011}{\emph{Phys. Rev. D}
  {\bfseries 106} (2022) 074011}
  [\href{https://arxiv.org/abs/2205.05702}{{\ttfamily 2205.05702}}].

\bibitem{Bhattacharya:2023qet}
A.~Bhattacharya, J.K.L.~Michel, M.D.~Schwartz, I.W.~Stewart and X.~Zhang,
  \emph{{NNLL resummation of Sudakov shoulder logarithms in the heavy jet mass
  distribution}}, \href{https://doi.org/10.1007/JHEP11(2023)080}{\emph{JHEP}
  {\bfseries 11} (2023) 080}
  [\href{https://arxiv.org/abs/2306.08033}{{\ttfamily 2306.08033}}].

\bibitem{Benitez:2025vsp}
M.A.~Benitez, A.~Bhattacharya, A.H.~Hoang, V.~Mateu, M.D.~Schwartz,
  I.W.~Stewart et~al., \emph{{A precise determination of $\alpha_s$ from the
  heavy jet mass distribution}},
  \href{https://doi.org/10.21468/SciPostPhys.21.3.063}{\emph{SciPost Phys.}
  {\bfseries 21} (2026) 063}
  [\href{https://arxiv.org/abs/2502.12253}{{\ttfamily 2502.12253}}].

\bibitem{Clingerman:2026ynw}
L.~Clingerman and X.~Zhang, \emph{{Heavy Jet Mass in Hadronic Higgs Decays}},
  \href{https://arxiv.org/abs/2607.25187}{{\ttfamily 2607.25187}}.

\bibitem{Schwartz:2026ekw}
M.D.~Schwartz, \emph{{Resummation of the C-Parameter Sudakov Shoulder Using
  Effective Field Theory}},  \href{https://arxiv.org/abs/2601.02484}{{\ttfamily
  2601.02484}}.

\bibitem{Banfi:2001pb}
A.~Banfi, Y.L.~Dokshitzer, G.~Marchesini and G.~Zanderighi, \emph{{QCD analysis
  of D parameter in near to planar three jet events}},
  \href{https://doi.org/10.1088/1126-6708/2001/05/040}{\emph{JHEP} {\bfseries
  05} (2001) 040} [\href{https://arxiv.org/abs/hep-ph/0104162}{{\ttfamily
  hep-ph/0104162}}].

\bibitem{Arpino:2019ozn}
L.~Arpino, A.~Banfi and B.K.~El-Menoufi, \emph{{Near-to-planar three-jet events
  at NNLL accuracy}},
  \href{https://doi.org/10.1007/JHEP07(2020)171}{\emph{JHEP} {\bfseries 07}
  (2020) 171} [\href{https://arxiv.org/abs/1912.09341}{{\ttfamily
  1912.09341}}].

\bibitem{Aglietti:2026ksi}
U.G.~Aglietti, G.~Ferrera, W.-L.~Ju and J.~Miao, \emph{{The $C$-parameter at
  high precision in QCD: from the two-jet region to the Sudakov shoulder}},
  \href{https://arxiv.org/abs/2612.11520}{{\ttfamily 2612.11520}}.

\bibitem{Gerwick:2014gya}
E.~Gerwick, S.~H{\"o}che, S.~Marzani and S.~Schumann, \emph{{Soft evolution of
  multi-jet final states}},
  \href{https://doi.org/10.1007/JHEP02(2015)106}{\emph{JHEP} {\bfseries 02}
  (2015) 106} [\href{https://arxiv.org/abs/1411.7325}{{\ttfamily 1411.7325}}].

\bibitem{Baberuxki:2019ifp}
N.~Baberuxki, C.T.~Preuss, D.~Reichelt and S.~Schumann, \emph{{Resummed
  predictions for jet-resolution scales in multijet production in
  e$^{+}$e$^{-}$ annihilation}},
  \href{https://doi.org/10.1007/JHEP04(2020)112}{\emph{JHEP} {\bfseries 04}
  (2020) 112} [\href{https://arxiv.org/abs/1912.09396}{{\ttfamily
  1912.09396}}].

\bibitem{Sherpa:2024mfk}
{\scshape Sherpa} collaboration, \emph{{Event generation with Sherpa 3}},
  \href{https://doi.org/10.1007/JHEP12(2024)156}{\emph{JHEP} {\bfseries 12}
  (2024) 156} [\href{https://arxiv.org/abs/2410.22148}{{\ttfamily
  2410.22148}}].

\bibitem{Gleisberg:2008fv}
T.~Gleisberg and S.~H{\"o}che, \emph{{Comix, a new matrix element generator}},
  \href{https://doi.org/10.1088/1126-6708/2008/12/039}{\emph{JHEP} {\bfseries
  12} (2008) 039} [\href{https://arxiv.org/abs/0808.3674}{{\ttfamily
  0808.3674}}].

\bibitem{Krauss:2001iv}
F.~Krauss, R.~Kuhn and G.~Soff, \emph{{AMEGIC++ 1.0: A Matrix element generator
  in C++}}, \href{https://doi.org/10.1088/1126-6708/2002/02/044}{\emph{JHEP}
  {\bfseries 02} (2002) 044}
  [\href{https://arxiv.org/abs/hep-ph/0109036}{{\ttfamily hep-ph/0109036}}].

\bibitem{Gleisberg:2007md}
T.~Gleisberg and F.~Krauss, \emph{{Automating dipole subtraction for QCD NLO
  calculations}},
  \href{https://doi.org/10.1140/epjc/s10052-007-0495-0}{\emph{Eur. Phys. J. C}
  {\bfseries 53} (2008) 501} [\href{https://arxiv.org/abs/0709.2881}{{\ttfamily
  0709.2881}}].

\bibitem{Catani:1996vz}
S.~Catani and M.H.~Seymour, \emph{{A General algorithm for calculating jet
  cross-sections in NLO QCD}},
  \href{https://doi.org/10.1016/S0550-3213(96)00589-5}{\emph{Nucl. Phys. B}
  {\bfseries 485} (1997) 291}
  [\href{https://arxiv.org/abs/hep-ph/9605323}{{\ttfamily hep-ph/9605323}}].

\bibitem{Buccioni:2019sur}
F.~Buccioni, J.-N.~Lang, J.M.~Lindert, P.~Maierh{\"o}fer, S.~Pozzorini,
  H.~Zhang et~al., \emph{{OpenLoops 2}},
  \href{https://doi.org/10.1140/epjc/s10052-019-7306-2}{\emph{Eur. Phys. J. C}
  {\bfseries 79} (2019) 866}
  [\href{https://arxiv.org/abs/1907.13071}{{\ttfamily 1907.13071}}].

\bibitem{Denner:2016kdg}
A.~Denner, S.~Dittmaier and L.~Hofer, \emph{{COLLIER: a fortran-based Complex
  One-Loop LIbrary in Extended Regularizations}},
  \href{https://doi.org/10.1016/j.cpc.2016.10.013}{\emph{Comput. Phys. Commun.}
  {\bfseries 212} (2017) 220}
  [\href{https://arxiv.org/abs/1604.06792}{{\ttfamily 1604.06792}}].

\bibitem{vanHameren:2010cp}
A.~van Hameren, \emph{{OneLOop: For the evaluation of one-loop scalar
  functions}}, \href{https://doi.org/10.1016/j.cpc.2011.06.011}{\emph{Comput.
  Phys. Commun.} {\bfseries 182} (2011) 2427}
  [\href{https://arxiv.org/abs/1007.4716}{{\ttfamily 1007.4716}}].

\bibitem{Reichelt:2021svh}
D.~Reichelt, S.~Caletti, O.~Fedkevych, S.~Marzani, S.~Schumann and G.~Soyez,
  \emph{{Phenomenology of jet angularities at the LHC}},
  \href{https://doi.org/10.1007/JHEP03(2022)131}{\emph{JHEP} {\bfseries 03}
  (2022) 131} [\href{https://arxiv.org/abs/2112.09545}{{\ttfamily
  2112.09545}}].

\bibitem{Winter:2003tt}
J.-C.~Winter, F.~Krauss and G.~Soff, \emph{{A Modified cluster hadronization
  model}}, \href{https://doi.org/10.1140/epjc/s2004-01960-8}{\emph{Eur. Phys.
  J. C} {\bfseries 36} (2004) 381}
  [\href{https://arxiv.org/abs/hep-ph/0311085}{{\ttfamily hep-ph/0311085}}].

\bibitem{Chahal:2022rid}
G.S.~Chahal and F.~Krauss, \emph{{Cluster Hadronisation in Sherpa}},
  \href{https://doi.org/10.21468/SciPostPhys.13.2.019}{\emph{SciPost Phys.}
  {\bfseries 13} (2022) 019}
  [\href{https://arxiv.org/abs/2203.11385}{{\ttfamily 2203.11385}}].

\bibitem{Andersson:1983ia}
B.~Andersson, G.~Gustafson, G.~Ingelman and T.~Sj{\"o}strand, \emph{{Parton
  Fragmentation and String Dynamics}},
  \href{https://doi.org/10.1016/0370-1573(83)90080-7}{\emph{Phys. Rept.}
  {\bfseries 97} (1983) 31}.

\bibitem{Bierlich:2022pfr}
C.~Bierlich et~al., \emph{{A comprehensive guide to the physics and usage of
  PYTHIA 8.3}},
  \href{https://doi.org/10.21468/SciPostPhysCodeb.8}{\emph{SciPost Phys.
  Codeb.} {\bfseries 2022} (2022) 8}
  [\href{https://arxiv.org/abs/2203.11601}{{\ttfamily 2203.11601}}].

\bibitem{ALEPH:1996oqp}
{\scshape ALEPH} collaboration, \emph{{Studies of quantum chromodynamics with
  the ALEPH detector}},
  \href{https://doi.org/10.1016/S0370-1573(97)00045-8}{\emph{Phys. Rept.}
  {\bfseries 294} (1998) 1}.

\bibitem{ALEPH:2003obs}
{\scshape ALEPH} collaboration, \emph{{Studies of QCD at $e^+e^-$
  centre-of-mass energies between 91 GeV and 209 GeV}},
  \href{https://doi.org/10.1140/epjc/s2004-01891-4}{\emph{Eur. Phys. J. C}
  {\bfseries 35} (2004) 457}.

\bibitem{DELPHI:1996sen}
{\scshape DELPHI} collaboration, \emph{{Tuning and test of fragmentation models
  based on identified particles and precision event shape data}},
  \href{https://doi.org/10.1007/s002880050295}{\emph{Z. Phys. C} {\bfseries 73}
  (1996) 11}.

\bibitem{DELPHI:2000uri}
{\scshape DELPHI} collaboration, \emph{{Consistent measurements of $\alpha_s$
  from precise oriented event shape distributions}},
  \href{https://doi.org/10.1007/s100520000354}{\emph{Eur. Phys. J. C}
  {\bfseries 14} (2000) 557}
  [\href{https://arxiv.org/abs/hep-ex/0002026}{{\ttfamily hep-ex/0002026}}].

\bibitem{L3:1992nwf}
{\scshape L3} collaboration, \emph{{Studies of hadronic event structure and
  comparisons with QCD models at the $Z^0$ resonance}},
  \href{https://doi.org/10.1007/BF01558288}{\emph{Z. Phys. C} {\bfseries 55}
  (1992) 39}.

\bibitem{L3:2004cdh}
{\scshape L3} collaboration, \emph{{Studies of hadronic event structure in
  $e^{+} e^{-}$ annihilation from 30 GeV to 209 GeV with the L3 detector}},
  \href{https://doi.org/10.1016/j.physrep.2004.07.002}{\emph{Phys. Rept.}
  {\bfseries 399} (2004) 71}
  [\href{https://arxiv.org/abs/hep-ex/0406049}{{\ttfamily hep-ex/0406049}}].

\bibitem{OPAL:2004wof}
{\scshape OPAL} collaboration, \emph{{Measurement of event shape distributions
  and moments in $e^+e^-\to$ hadrons at 91--209 GeV and a determination of
  $\alpha_s$}}, \href{https://doi.org/10.1140/epjc/s2005-02120-6}{\emph{Eur.
  Phys. J. C} {\bfseries 40} (2005) 287}
  [\href{https://arxiv.org/abs/hep-ex/0503051}{{\ttfamily hep-ex/0503051}}].

\bibitem{SLD:1994idb}
{\scshape SLD} collaboration, \emph{{Measurement of $\alpha_s(M_Z^2)$ from
  hadronic event observables at the $Z^0$ resonance}},
  \href{https://doi.org/10.1103/PhysRevD.51.962}{\emph{Phys. Rev. D} {\bfseries
  51} (1995) 962} [\href{https://arxiv.org/abs/hep-ex/9501003}{{\ttfamily
  hep-ex/9501003}}].

\bibitem{Gehrmann-DeRidder:2007vsv}
A.~Gehrmann-De~Ridder, T.~Gehrmann, E.W.N.~Glover and G.~Heinrich, \emph{{NNLO
  corrections to event shapes in $e^+e^-$ annihilation}},
  \href{https://doi.org/10.1088/1126-6708/2007/12/094}{\emph{JHEP} {\bfseries
  12} (2007) 094} [\href{https://arxiv.org/abs/0711.4711}{{\ttfamily
  0711.4711}}].

\bibitem{Luisoni:2020efy}
G.~Luisoni, P.F.~Monni and G.P.~Salam, \emph{{$C$-parameter hadronisation in
  the symmetric 3-jet limit and impact on $\alpha_s$ fits}},
  \href{https://doi.org/10.1140/epjc/s10052-021-08941-z}{\emph{Eur. Phys. J. C}
  {\bfseries 81} (2021) 158}
  [\href{https://arxiv.org/abs/2012.00622}{{\ttfamily 2012.00622}}].

\bibitem{Caola:2022vea}
F.~Caola, S.~Ferrario~Ravasio, G.~Limatola, K.~Melnikov, P.~Nason and
  M.A.~{\"O}z{\c{c}}elik, \emph{{Linear power corrections to e$^{+}$e$^{-}$
  shape variables in the three-jet region}},
  \href{https://doi.org/10.1007/JHEP12(2022)062}{\emph{JHEP} {\bfseries 12}
  (2022) 062} [\href{https://arxiv.org/abs/2204.02247}{{\ttfamily
  2204.02247}}].

\bibitem{Banfi:2004yd}
A.~Banfi, G.P.~Salam and G.~Zanderighi, \emph{{Principles of general
  final-state resummation and automated implementation}},
  \href{https://doi.org/10.1088/1126-6708/2005/03/073}{\emph{JHEP} {\bfseries
  03} (2005) 073} [\href{https://arxiv.org/abs/hep-ph/0407286}{{\ttfamily
  hep-ph/0407286}}].

\bibitem{Banfi:2016zlc}
A.~Banfi, H.~McAslan, P.F.~Monni and G.~Zanderighi, \emph{{The two-jet rate in
  $e^+e^-$ at next-to-next-to-leading-logarithmic order}},
  \href{https://doi.org/10.1103/PhysRevLett.117.172001}{\emph{Phys. Rev. Lett.}
  {\bfseries 117} (2016) 172001}
  [\href{https://arxiv.org/abs/1607.03111}{{\ttfamily 1607.03111}}].

\end{thebibliography}\endgroup
\end{document}